\documentclass[aps,pre,reprint,superscriptaddress,showkeys,floatfix]{revtex4-2}
\usepackage{graphicx}
\usepackage{amsmath,amssymb}
\usepackage{booktabs}
\newcounter{algorithm}
\usepackage{algorithmic}

\begin{document}

\title{Software prefetch optimization for event-driven
molecular dynamics of hard particles}

\author{Nobuaki Murase}
\affiliation{Graduate School of Engineering, Nagoya Institute of Technology,
Gokiso-cho, Showa-ku, Nagoya 466-8555, Japan}
\author{Masahiro Miwa}
\affiliation{Graduate School of Engineering, Nagoya Institute of Technology,
Gokiso-cho, Showa-ku, Nagoya 466-8555, Japan}
\author{Masaharu Isobe}
\email{isobe@nitech.ac.jp}
\affiliation{Graduate School of Engineering, Nagoya Institute of Technology,
Gokiso-cho, Showa-ku, Nagoya 466-8555, Japan}

\begin{abstract}
Event-driven molecular dynamics (EDMD) is the method of choice for simulating hard-particle systems, underpinning studies of phase behavior, nucleation, and glassy dynamics, as well as of non-equilibrium phenomena ranging from granular to active matter. Decades of algorithmic refinement---single-event scheduling, hybrid event calendars, and optimized neighbor searches---have reduced the computational cost per event to the point where, as we show, the dominant bottleneck for large systems is no longer arithmetic but memory-access latency: the irregular, data-dependent access pattern of event processing defeats hardware prefetching once the particle data outgrow the processor cache. We eliminate this bottleneck by exploiting a structural feature that is unique to event-driven simulation: upcoming events are encoded in the event calendar before they are processed. A multi-stage software-prefetch pipeline, staged across consecutive events so as to resolve the pointer-chasing dependency from particle pairs to their neighbor lists, overlaps DRAM transfers with useful computation. The optimization leaves the algorithm, the event ordering, and the trajectories bit-for-bit unchanged, yet accelerates simulations of hard disks and hard spheres by 15--25\% for $N \gtrsim 10^{5}$ across mono- and polydisperse systems in two and three dimensions, outperforming existing EDMD codes. Our results demonstrate that hardware-aware event scheduling opens a new axis of optimization for event-driven algorithms in general.

\end{abstract}
\maketitle

\section{Introduction}\label{sec:intro}

Hard disks and hard spheres are the \emph{Ising models} of soft matter: minimal systems governed solely by excluded volume, yet rich enough to capture entropy-driven ordering, vitrification, and anomalous transport~\cite{royall2024}. Since the pioneering simulations of Alder and Wainwright~\cite{alder1957,alder1959}, they have delivered a remarkable series of discoveries---the fluid--solid transition of purely repulsive spheres in three dimensions~\cite{alder1957,wood1957,hoover1968,isobe2015}, the two-stage melting scenario in two dimensions, with a first-order liquid--hexatic transition followed by a continuous hexatic--solid transition~\cite{alder1962,bernard2011,engel2013}, spontaneous crystal nucleation from the fluid~\cite{auer2001,pusey2009} and even from the glass~\cite{zaccarelli2009}, with complex binary crystals now accessible through swap-augmented dynamics~\cite{bommineni2019,bommineni2020,rayavarapu2025}, dynamical arrest and heterogeneity in glass formers~\cite{pusey1987,parisi2010,isobe2016dft}, and hydrodynamic long-time tails in equilibrium fluctuations~\cite{alder1970,isobe2008,isobe2009,isobe2012bop}. The same framework extends naturally to non-equilibrium settings, from granular gases~\cite{isobe2003,isobe2012granular} to active matter~\cite{murase2026}.

Behind nearly all of these advances stands a single computational engine: event-driven molecular dynamics (EDMD)~\cite{alder1959,rapaport2004,isobe2016review}. Instead of integrating discretized equations of motion, EDMD propagates the system analytically from one collision to the next, resolving each event in exact order. The resulting trajectories are free of discretization error and faithfully Newtonian---an essential property when the physics resides in the dynamics itself, as in nucleation pathways~\cite{auer2001,pusey2009,zaccarelli2009,bommineni2019,bommineni2020,rayavarapu2025}, the aging and devitrification of glasses~\cite{zaccarelli2009,pusey1987}, and the slow power-law decay of correlation functions~\cite{alder1970,isobe2008,isobe2009,isobe2012bop}.

Over the past several decades, considerable effort has been devoted to optimizing EDMD algorithms~\cite{alder1959,erpenbeck1977}. The modern algorithmic framework was established in a landmark paper by Rapaport~\cite{rapaport1980}, who combined cell subdivision, implemented via cell-crossing events, with a binary-tree event calendar---reducing event management to $\mathcal{O}(\log N)$ per event and transforming EDMD from a small-$N$ technique into a practical tool for large systems. Subsequent milestones refined each ingredient of this framework: the systematic development and benchmarking of priority-queue structures~\cite{shida1992,marin1993,marin1995,krantz1996}, culminating in the hybrid tree--bucket calendar of Paul~\cite{paul2007}, which achieves $\mathcal{O}(1)$ scheduling complexity per event; delayed-state (``false positioning'') updates with per-particle local clocks, which advance particle positions only when they are actually needed~\cite{smith1997}; single-event (``local minima'') scheduling, introduced by Lubachevsky~\cite{lubachevsky1991} and developed further by Mar\'in \emph{et al.}~\cite{marin1993,marin1995}, which schedules only the earliest event per particle and thereby avoids predicting events that are destined to be invalidated; and grid- and neighbor-list strategies that minimize the number of collision candidates per event~\cite{isobe1999,donev2005}. Parallel EDMD schemes have also been developed~\cite{miller2004}, although the intrinsically asynchronous, sequentially dependent nature of collision resolution makes parallelization notoriously difficult. Recently, Smallenburg~\cite{smallenburg2022} integrated these paradigms into an optimized single-core hard-sphere framework that outperforms established packages such as DynamO~\cite{bannerman2011} by a factor of 5--10. A complementary recent development, the Newtonian event-chain algorithm~\cite{klement2019}, blends event-chain Monte Carlo with Newtonian dynamics to accelerate the equilibration of hard-particle systems. Despite these algorithmic breakthroughs, however, an architectural constraint remains: performance degrades noticeably once the particle data outgrow the processor cache ($N \gtrsim 10^{4}$)~\cite{smallenburg2022}. Consecutive collision events follow an inherently pseudo-random spatial sequence dictated by the event calendar rather than by storage order, so the particle data required by successive events reside at essentially uncorrelated memory addresses---defeating both temporal data reuse and hardware stride prefetchers. For this reason, optimizing EDMD simulations with respect to cache usage has been considered inherently difficult~\cite{smallenburg2022}.

In this paper, we demonstrate that this memory-bound bottleneck can be overcome through the strategic use of software prefetch instructions. The core insight is simple yet effective: in a single-event EDMD workflow, the ordered event calendar exposes not only the next collision but a short horizon of forthcoming events, whose particle identifiers are known well before the current collision is resolved. Non-blocking prefetch instructions for the data of forthcoming events can therefore be issued while the physics of the current event is being computed, hiding memory latency behind useful CPU cycles. Because resolving the current collision can invalidate forthcoming events or insert new ones ahead of them, this look-ahead is speculative; a misprediction, however, never affects correctness, since an unnecessary prefetch merely warms the cache---the algorithm, the event ordering, and the trajectories remain bit-for-bit identical. Implementing this prefetch-based scheduling in a high-performance EDMD code for two-dimensional hard disks and three-dimensional hard spheres, we obtain consistent speedups of 15--25\% for large systems ($N > 10^{5}$) relative to the identical code without prefetching. The approach requires only minimal, non-intrusive modifications to existing EDMD pipelines, and it generalizes to any discrete-event simulation that maintains a sorted event queue.

The remainder of this paper is organized as follows. In Sec.~\ref{sec:algorithm} we formalize the standard EDMD framework and introduce our prefetch-based scheduling strategy. Section~\ref{sec:benchmarks} presents systematic benchmark results as a function of system size in two and three dimensions. Section~\ref{sec:conclusion} discusses broader applications and extensions of the method and closes with a summary and outlook. Two appendices complete the picture: \ref{app:nec} compares our code with the Newtonian event-chain algorithm, and \ref{app:cpu} examines how the measured speedup depends on the processor.

\section{Algorithm}\label{sec:algorithm}

\subsection{Event-driven molecular dynamics}\label{sec:edmd}

We consider a system of $N$ hard particles (disks in 2D or spheres in 3D) of equal mass $m$ in a periodic simulation box. Each particle $i$ has position $\mathbf{r}_i$, velocity $\mathbf{v}_i$, and radius $\sigma_i$. Between collisions, particles move in straight lines at constant velocity. A collision between particles $i$ and $j$ occurs when $|\mathbf{r}_{ij}(t)| = \sigma_{ij} \equiv \sigma_i + \sigma_j$, where $\mathbf{r}_{ij} = \mathbf{r}_i - \mathbf{r}_j$. Given the current separation $\mathbf{r}_{ij}$ and the relative velocity $\mathbf{v}_{ij} = \mathbf{v}_i - \mathbf{v}_j$, the time until collision is
\begin{equation}\label{eq:tcol}
t_{\rm col} = \frac{-b - \sqrt{b^{2} - v_{ij}^{2}\,(r_{ij}^{2} - \sigma_{ij}^{2})}}{v_{ij}^{2}},
\end{equation}
where $b = \mathbf{r}_{ij}\cdot\mathbf{v}_{ij}$. A collision is predicted only when $b < 0$ and the discriminant is non-negative. The velocity changes $\delta\mathbf{v}_i$ and $\delta\mathbf{v}_j$ of the pair $(i,j)$ in an elastic collision are
\begin{equation}\label{eq:dv}
\delta\mathbf{v}_i = -\frac{b}{\sigma_{ij}^{2}}\,\mathbf{r}_{ij},
\qquad
\delta\mathbf{v}_j = \frac{b}{\sigma_{ij}^{2}}\,\mathbf{r}_{ij}.
\end{equation}
Here $\mathbf{r}_{ij}$ is evaluated at contact, where $|\mathbf{r}_{ij}| = \sigma_{ij}$, so that $\mathbf{r}_{ij}/\sigma_{ij}^{2} = \hat{\mathbf{r}}_{ij}/\sigma_{ij}$ and the right-hand sides of Eq.~(\ref{eq:dv}) indeed carry the dimension of velocity. These updates conserve both the total momentum and the kinetic energy, as required for elastic hard-particle collisions.

Because the particles do not interact between contacts, the entire trajectory is determined by the ordered sequence of collision times. EDMD therefore reduces the dynamics to the repeated selection and resolution of the single earliest pending event, rather than to the synchronous time-stepping of continuous-potential MD. The central data structure is an \emph{event calendar} holding, for each particle, its next predicted event---either a collision or a bookkeeping event such as a neighbor-list renewal. The simulation advances by extracting the globally earliest event from the calendar, transporting the participating particle(s) to that event time, and applying Eq.~(\ref{eq:dv}). Crucially, resolving a collision alters the trajectories of only the two participants, so only the events involving those particles are invalidated; every other pending event remains valid. Each processed collision thus triggers the prediction of new events for the two participants and their reinsertion into the calendar, while the rest of the calendar is left untouched. The efficiency of a modern EDMD code hinges on performing this extract--invalidate--reschedule cycle, repeated billions of times, at the lowest possible cost per event.

Our implementation follows the modern EDMD framework~\cite{smallenburg2022}: (i) an event calendar based on the hybrid binary-tree/bucket-list structure of Paul~\cite{paul2007}, achieving $\mathcal{O}(1)$ amortized cost per event; (ii) neighbor lists as described by Donev \emph{et al.}~\cite{donev2005}, with a shell parameter $\alpha = 0.5$; and (iii) single-event scheduling proposed by Lubachevsky~\cite{lubachevsky1991}, in which only the first predicted event is stored for each particle.

\subsection{Cache misses in EDMD}\label{sec:cache}

As the number of particles grows, the working set of an EDMD simulation---the particle coordinates, the velocities, the event-calendar entries, and the neighbor lists---eventually exceeds the on-chip cache capacity, so that an increasing fraction of memory references must be served from main memory (DRAM). On modern processors the access latency spans roughly one to four cycles for the L1 cache but is of the order of a hundred cycles or more for DRAM; this two-order-of-magnitude gap makes the cache hit rate, rather than the raw instruction count, the decisive factor governing execution speed in the memory-bound regime. Cache hit rates are high when accesses are contiguous or exhibit a regular stride---precisely the pattern that hardware prefetchers are designed to detect and exploit. EDMD, however, violates this assumption: each collision event references a pair of particles and their neighbor lists, whose memory addresses are effectively uncorrelated with those of the preceding event, so that both temporal data reuse and hardware stride prefetching are largely defeated and cache misses become frequent. As a concrete estimate, storing the positions, the velocities, and the associated event and neighbor-list metadata requires roughly 100--200 bytes per particle; for $N = 10^{5}$ this amounts to a footprint of order 10--20\,MB, which substantially exceeds a typical L2 cache and is comparable to, or larger than, the shared L3 cache of the processors used here (15--64\,MB; see Tables~\ref{tab:hardware} and \ref{tab:hardware2}).

\subsection{Prefetch-based scheduling}\label{sec:prefetch}

\begin{figure*}[t]
\refstepcounter{algorithm}\label{alg:prefetch}
\hrule\smallskip
\noindent\textbf{Algorithm \thealgorithm.} EDMD event loop with multi-stage prefetch-based scheduling.\par\smallskip\hrule\smallskip
\begin{algorithmic}[1]
\STATE Initialize the event calendar for all particles
\WHILE{simulation not complete}
  \STATE Take the current event $E_n$ from the head of the calendar
  \STATE Read the look-ahead events $E_{n+1}$, $E_{n+2}$, $E_{n+3}$ afresh from the calendar
  \STATE \COMMENT{Issue the multi-stage prefetches for forthcoming events}
  \STATE \texttt{\_mm\_prefetch}$(\&P_i$ of $E_{n+3})$ \COMMENT{stage 1: leading particle}
  \STATE \texttt{\_mm\_prefetch}$(\&P_j$ of $E_{n+2})$ \COMMENT{stage 2: partner particle}
  \STATE \texttt{\_mm\_prefetch}$(\&\mathrm{NN}(P_i)$ of $E_{n+1})$ \COMMENT{stage 3: neighbor list of $P_i$}
  \STATE \texttt{\_mm\_prefetch}$(\&\mathrm{NN}(P_j)$ of $E_{n+1})$ \COMMENT{stage 3: neighbor list of $P_j$}
  \STATE \COMMENT{Process the current event $E_n$; its data are already cached}
  \STATE Resolve the collision of particles $P_i$, $P_j$ in $E_n$
  \STATE Update the particle positions and velocities
  \STATE Predict new events for both particles and insert them into the calendar
\ENDWHILE
\end{algorithmic}
\smallskip\hrule
\end{figure*}

To hide this data-access latency, we employ software prefetching. Unlike a hardware prefetcher, a software prefetch instruction explicitly names the target address at the instruction level and therefore accommodates the irregular, data-dependent access pattern of EDMD. Merely issuing a prefetch immediately before the data are used, however, does not help: because a DRAM transfer takes of the order of a hundred cycles, the prefetch must be issued far enough ahead that a comparable amount of useful computation can be executed before the reference occurs. This requirement is complicated by a pointer-chasing dependency in collision resolution: the colliding pair $P_i$, $P_j$ must be known before their neighbor lists $\mathrm{NN}(P_i)$, $\mathrm{NN}(P_j)$ can be addressed ($P_i \rightarrow P_j \rightarrow \mathrm{NN}$), so the target addresses become available only in stages.

We therefore adopt a multi-stage prefetch strategy that overlaps these dependent loads with computation drawn from several consecutive events. The current event $E_n$ is taken from the head of the calendar; the look-ahead events $E_{n+1}$, $E_{n+2}$, and $E_{n+3}$ are read from the calendar speculatively and may be superseded once $E_n$ is resolved. Even then, a prefetch to a no-longer-needed address is a non-binding hint that merely warms a cache line and never affects correctness. Expressed relative to the event $E_n$ currently being processed, the prefetch pipeline is organized into the following stages:
\begin{itemize}
\itemsep2pt
\item[] \textbf{At the $\mathbf{(n-3)}$-th collision:} prefetch the data for particle $P_i$.
\item[] \textbf{At the $\mathbf{(n-2)}$-th collision:} using the newly available information for $P_i$, prefetch the data for particle $P_j$.
\item[] \textbf{At the $\mathbf{(n-1)}$-th collision:} prefetch the data for the neighbor lists $\mathrm{NN}(P_i)$ and $\mathrm{NN}(P_j)$.
\item[] \textbf{At the $\mathbf{n}$-th collision:} execute the collision resolution using the data already loaded into the cache, while sequentially issuing the prefetches for subsequent events.
\end{itemize}
The list above follows a single event $E_n$ through the pipeline. Algorithm~\ref{alg:prefetch} describes the same pipeline from the viewpoint of a single loop iteration: while $E_n$ is being processed, the iteration issues the first stage for $E_{n+3}$ (particle $P_i$), the second stage for $E_{n+2}$ (particle $P_j$), and the third stage for $E_{n+1}$ (the neighbor lists $\mathrm{NN}(P_i)$ and $\mathrm{NN}(P_j)$). The two descriptions are therefore related by a shift of the event index: the prefetch for $P_i$ of an event is issued three iterations before that event is processed, the prefetch for $P_j$ two iterations before, and the prefetch for the neighbor lists one iteration before. In steady state every iteration issues one prefetch of each stage, each for a different forthcoming event.

No separate buffer of speculative events is maintained. At the beginning of every iteration the look-ahead events $E_{n+1}$, $E_{n+2}$, and $E_{n+3}$ are read afresh from the event calendar, i.e., after the rescheduling carried out in the previous iteration has been completed. Consequently, if the resolution of $E_n$ invalidates an event in the look-ahead window, or inserts a newly predicted event ahead of it, the next iteration automatically works with the updated calendar: the prefetches already issued for the superseded event are simply not used, and the event that now occupies its position receives only the remaining stages of the pipeline. In neither case is any explicit repair of the pipeline required. Such changes may reduce the effectiveness of prefetching in individual iterations, but they do not affect the correctness of the simulation, since the processed event is always the one taken from the head of the calendar. Any resulting performance losses are already included in the measured speedups reported in Sec.~\ref{sec:benchmarks} and \ref{app:cpu}.

\begin{figure}[t]
  \centering
  \includegraphics[width=\columnwidth]{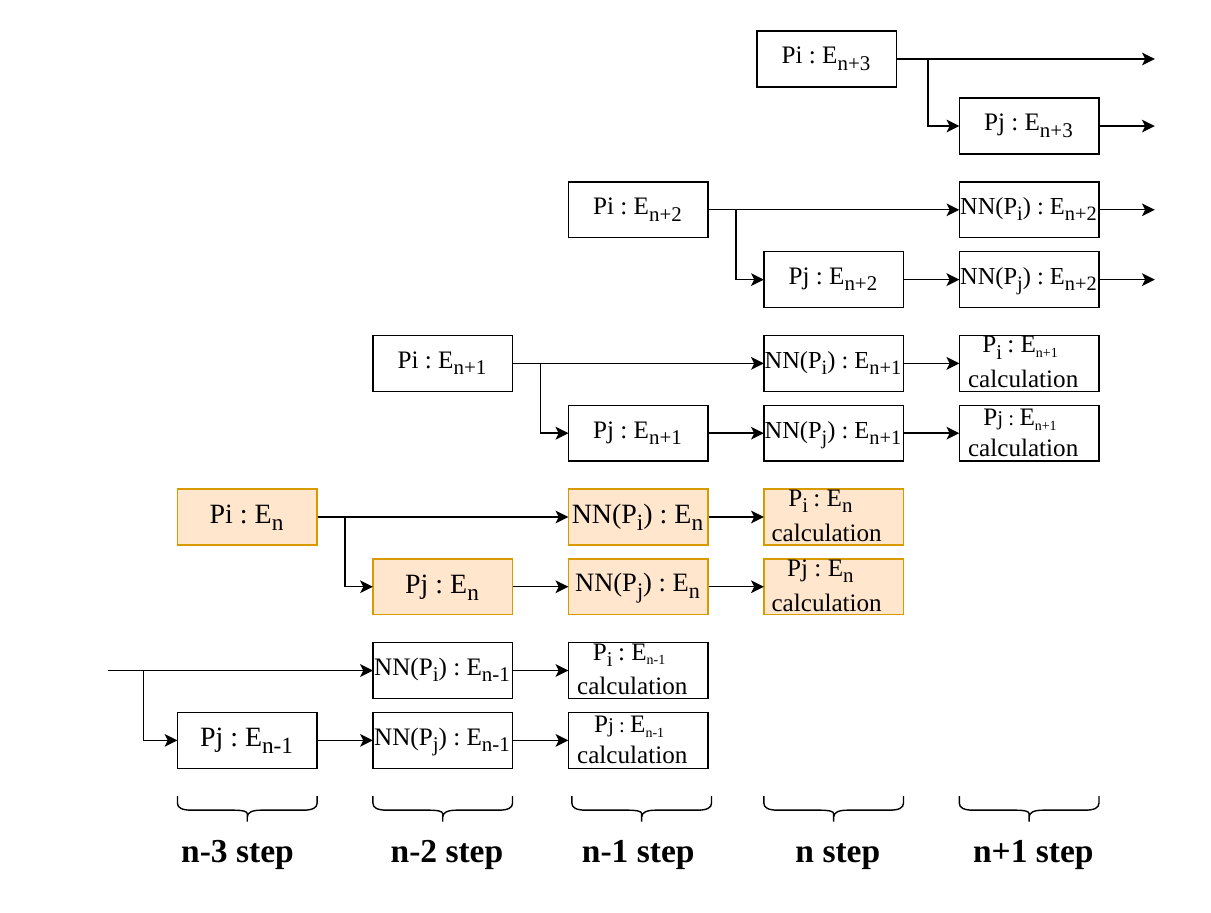}
  \caption{EDMD event loop with multi-stage prefetch-based scheduling. Arrows indicate data dependencies; prefetches for forthcoming events are issued while the current collision is being resolved. While $E_n$ is processed, stage~1 ($P_i$) is issued for $E_{n+3}$, stage~2 ($P_j$) for $E_{n+2}$, and stage~3 ($\mathrm{NN}$) for $E_{n+1}$ (cf.\ Algorithm~\ref{alg:prefetch}).}
  \label{fig:schematic}
\end{figure}

The structure of this multi-stage prefetch loop is outlined in Algorithm~\ref{alg:prefetch} and illustrated schematically in Fig.~\ref{fig:schematic}. By pipelining computation and memory access in this manner, the long DRAM latency is overlapped with useful work rather than exposed as idle stall cycles, enabling a level of execution efficiency in large-scale EDMD that was previously considered out of reach.

The prefetch is issued through the Intel Fortran intrinsic subroutine \texttt{MM\_PREFETCH} (the counterpart of the SSE intrinsic \texttt{\_mm\_prefetch} in C/C++), a non-blocking instruction that hints to the processor that a given memory address should be brought into the cache.

Each such request transfers one cache line, which is 64 bytes on the x86-64 processors used here. The instruction is advisory rather than mandatory: if the target is already cached it costs essentially nothing, and if it resides in main memory the transfer proceeds in the background while the processor continues with other work. A temporal-locality hint (\texttt{PREFETCH\_T0}) is used so that the prefetched line is placed in the cache level closest to the core. We emphasize that this optimization operates purely at the hardware level: it alters neither the algorithm, nor the ordering of events, nor the computed trajectory. The simulation output is therefore bit-for-bit identical with and without prefetching, which we have verified directly. To this end, the two variants were compiled with identical compiler options and started from the same initial configuration and velocities for three-dimensional hard spheres with $N = 1\,048\,576$. After $10^{8}$ collisions, the positions and velocities of all particles were written to binary files, and the files produced by the two variants were compared with the command \texttt{cmp}. They were found to be identical byte for byte, so that the trajectories coincide exactly, not merely to within round-off.

\begin{table}[t]
\caption{Hardware and software configuration used for the benchmarks of
  Sec.~\ref{sec:benchmarks} (denoted CPU1 in Table~\ref{tab:hardware2}).
  \label{tab:hardware}}
\begin{tabular}{@{}ll@{}}
\toprule
Item & Specification \\
\midrule
CPU        & Intel Xeon Gold 6312U \\
Cores      & 24 \\
Cache (L2) & 1280\,KB per core \\
Cache (L3) & 36\,MB (shared) \\
Memory     & 256\,GB \\
Compiler   & \texttt{ifort} (version 2021.10) \\
Flags      & \texttt{-O3 -qopenmp-simd -xAVX} \\
\bottomrule
\end{tabular}
\end{table}

\section{Benchmarks}\label{sec:benchmarks}

We test two variants of our EDMD code: (i) \emph{without prefetch}, a single-event EDMD with neighbor lists, algorithmically equivalent to the SingleEvent code of Smallenburg~\cite{smallenburg2022}, but implemented independently for both 2D and 3D; and (ii) \emph{with prefetch}, identical to the former except for the addition of the software prefetch instructions described in Sec.~\ref{sec:prefetch}. The two variants share an identical source tree apart from the prefetch calls, so that any difference in throughput is attributable solely to the prefetch optimization. Benchmarks are performed on the workstation summarized in Table~\ref{tab:hardware}. Unless stated otherwise, all timings are single-core measurements, and the throughput is reported as the number of collisions processed per CPU second.
The timing procedure is as follows. The CPU time is measured with the \texttt{cpu\_time} intrinsic function over the production run only, i.e., excluding the initialization, the equilibration, and all file output. Each data point is the average of five repeated runs started from the same equilibrated configuration; the run-to-run scatter is below 1\% of the mean, i.e., smaller than the symbol size in Figs.~\ref{fig:size_dep_2D}--\ref{fig:speedup_ratio}. For a given system size, the runs with and without prefetch---and, for the 3D benchmark of Fig.~\ref{fig:size_dep_3D}, the runs of the reference code of Smallenburg~\cite{smallenburg2022} (see Sec.~\ref{sec:sizedep})---were executed concurrently on the same machine, i.e., as two simultaneous jobs, or three when the reference code was included. Because these concurrent jobs share the L3 cache and the memory bandwidth, the codes being compared are always subject to the same load, so that their throughput ratios are fair; the absolute throughputs and the location of the crossover, however, are affected by this cache sharing and may differ from those of a single job running alone. For this comparison, the publicly available code of Smallenburg was compiled with the Intel oneAPI DPC++/C++ Compiler (version 2023.2) using the option \texttt{-O3} and run on the machine of Table~\ref{tab:hardware}; its results are labeled ``Ref'' in Fig.~\ref{fig:size_dep_3D}.
 The speedup ratios of Sec.~\ref{sec:speedup} are computed from these averages.

The packing fraction $\eta$ is defined as the fraction of the simulation box occupied by the particles, $\eta = N v_{\mathrm p}/V$, where $v_{\mathrm p}$ is the area (2D) or the volume (3D) of a single particle of radius $\sigma$ and $V$ is the corresponding area or volume of the box. Explicitly, for monodisperse systems,
\begin{equation}\label{eq:eta}
\eta_{\mathrm{2D}} = \frac{N \pi \sigma^{2}}{A},
\qquad
\eta_{\mathrm{3D}} = \frac{N\,\tfrac{4}{3}\pi \sigma^{3}}{V},
\end{equation}
where $A$ and $V$ denote the area and the volume of the simulation box in two and three dimensions, respectively.

For 3D hard spheres, the initial configurations are generated on an fcc lattice with $N = 4n^3$ particles, where $n$ is the number of unit cells per edge. We use $n = 8$--$80$, corresponding to $N = 2\,048$ to $2\,048\,000$, and fix the monodisperse packing fraction at $\eta = 0.49$, slightly below the freezing transition ($\eta_{\mathrm{f}} \simeq 0.494$)~\cite{alder1968,isobe2015,isobe2016review}. The 2D hard-disk systems are prepared analogously, with the initial configurations placed on a triangular lattice and the monodisperse packing fraction fixed at $\eta = 0.70$, which lies near the boundary of the fluid--coexistence region~\cite{bernard2011,engel2013}. In every case the system first relaxes from the lattice into a disordered fluid and is allowed to equilibrate sufficiently; measurements are started only after this equilibration. Each benchmark then runs for at least $10^8$ collisions, and the average throughput over this production run is recorded.

\subsection{System-size dependence}\label{sec:sizedep}

\begin{figure}[tb]
  \centering
  \includegraphics[width=\columnwidth]{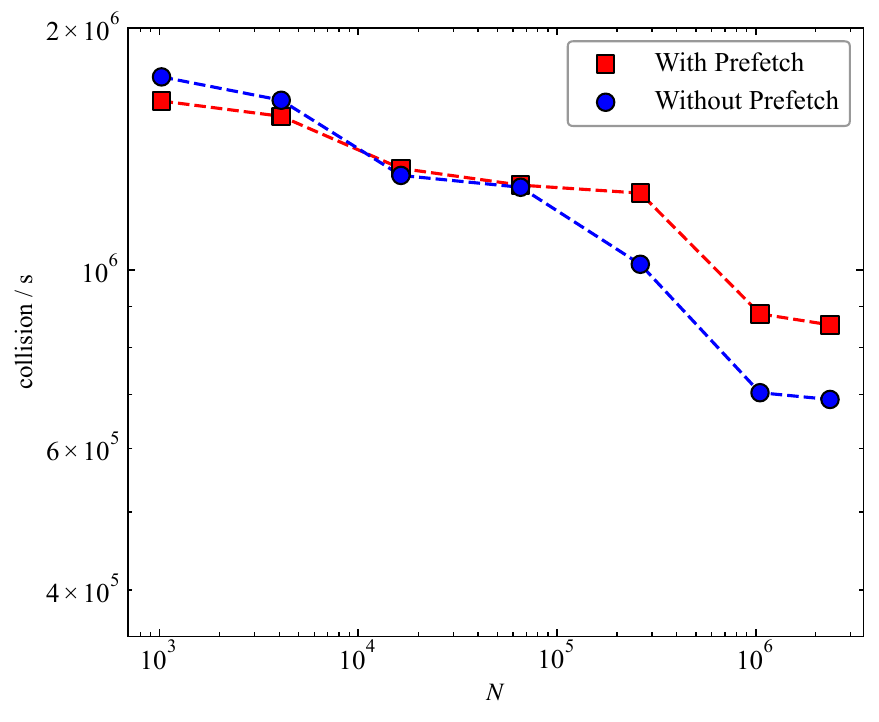}
  \caption{System-size dependence of the number of collisions per CPU second for 2D monodisperse hard disks at $\eta = 0.70$, comparing the codes without and with prefetch.}
  \label{fig:size_dep_2D}
\end{figure}

Figure~\ref{fig:size_dep_2D} shows the throughput as a function of system size for 2D hard disks ($N = 1\,024$ to $1\,960\,000$). For small systems ($N \lesssim 4 \times 10^{3}$), where all the particle data fit within the processor cache, the code with prefetch offers no advantage and is in fact slightly slower, by 5--7\%, owing to the small overhead of the prefetch instructions themselves (see Sec.~\ref{sec:speedup}). Beyond $N \approx 10^{4}$ the cache no longer holds the working set, and the code without prefetch exhibits a characteristic sharp drop in throughput caused by frequent cache misses. The prefetch shifts the threshold system size $N_{\mathrm t}$, at which this sharp drop sets in, to larger $N$; even beyond $N_{\mathrm t}$, the code with prefetch maintains a significantly higher throughput than the code without prefetch.

\begin{figure}[tb]
  \centering
  \includegraphics[width=\columnwidth]{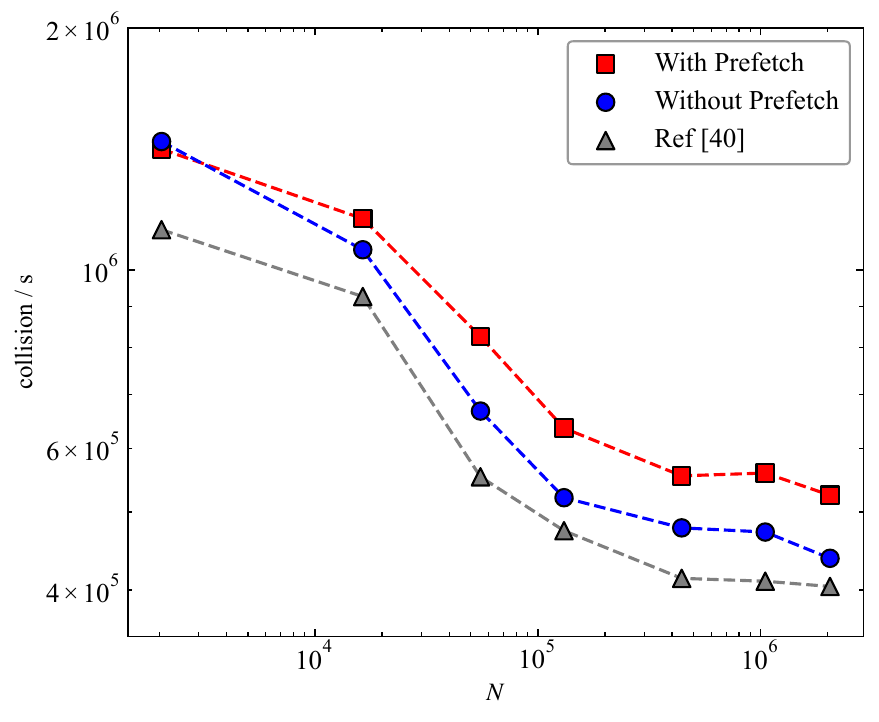}
  \caption{System-size dependence of the number of collisions per CPU second for 3D monodisperse hard spheres at $\eta = 0.49$, comparing the codes without and with prefetch, along with benchmarks measured using the publicly available code of Smallenburg~\cite{smallenburg2022} (labeled ``Ref'').}
  \label{fig:size_dep_3D}
\end{figure}

The 3D hard-sphere results, shown in Fig.~\ref{fig:size_dep_3D}, are qualitatively similar to the 2D case: the prefetch optimization becomes effective for $N \gtrsim 10^{4}$ and yields speedups of 16--22\% for $N > 10^{5}$. We note that our code without prefetch already performs comparably to the SingleEvent code of Smallenburg~\cite{smallenburg2022}, confirming that the algorithmic implementation is equivalent and that the performance gains are attributable solely to the prefetch optimization. 

\subsection{Speedup analysis}\label{sec:speedup}

\begin{figure}[tb]
  \centering
  \includegraphics[width=\columnwidth]{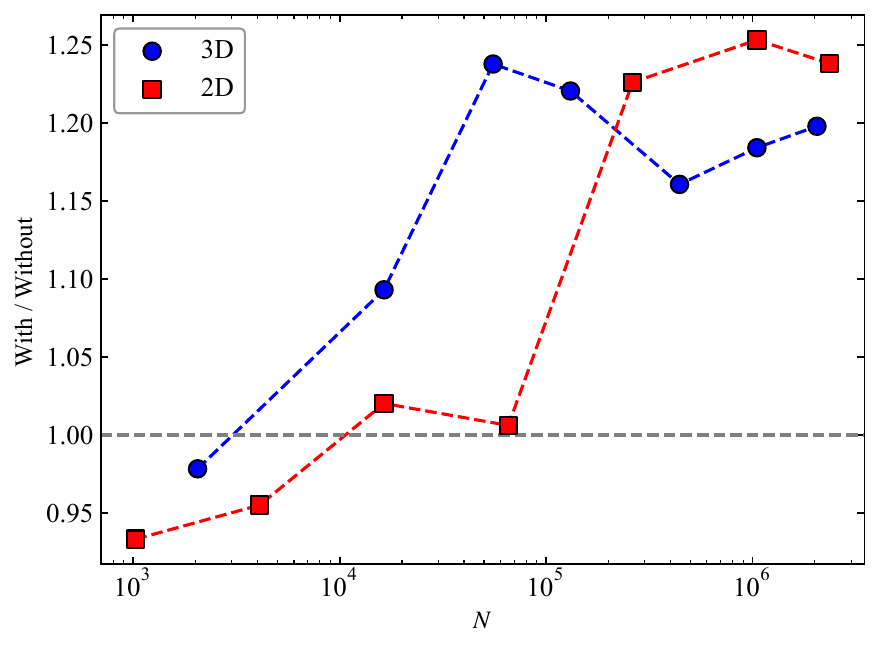}
  \caption{Speedup ratio (with prefetch / without prefetch) as a function of system size $N$, for both 2D and 3D systems.}
  \label{fig:speedup_ratio}
\end{figure}

To isolate the effect of the prefetch optimization, we plot the performance ratio (with prefetch / without prefetch) as a function of system size in Fig.~\ref{fig:speedup_ratio}. For small systems ($N \lesssim 4 \times 10^{3}$), where the working set fits in the cache and misses are rare, there is no latency to hide: the ratio is close to unity in 3D and slightly below it in 2D (0.93--0.95), reflecting the small overhead of the prefetch instructions themselves, which is not compensated in this regime. A clear crossover appears around $N \approx 10^{4}$, coinciding with the system size at which the particle data outgrow the L2/L3 cache. For $N > 10^{5}$ the speedup saturates at approximately $1.15$--$1.25$ (a $15$--$25\%$ improvement), indicating that the multi-stage prefetch masks the majority of the cache-miss latency. The asymptotic value is expected to depend on the processor architecture---specifically on the ratio of the memory latency to the computational cost per event---so the crossover location and the plateau height may differ on other hardware; the values reported here correspond to the processor of Table~\ref{tab:hardware}, and \ref{app:cpu} quantifies the variation across five machines.

\section{Concluding Remarks}\label{sec:conclusion}

We have demonstrated that software prefetch instructions substantially accelerate event-driven molecular dynamics of hard particles in the large-system regime where cache misses dominate the execution time, yielding speedups of 15--25\% on the reference machine. Combined with established algorithmic optimizations~\cite{smallenburg2022}---single-event scheduling, neighbor lists, and efficient event calendars---the resulting code constitutes, to the best of our knowledge, the fastest single-processor EDMD implementation for hard-particle systems currently available. The key observation is structural: event-driven simulation exposes an ordered calendar of forthcoming events, so the particle data needed in the near future can be identified and prefetched in advance---an opportunity that is absent in time-stepping molecular dynamics, where the interaction partners of the next step are not known \emph{a priori}.

The benefit is not restricted to the monodisperse systems on which the benchmarks of Sec.~\ref{sec:benchmarks} were performed. We have repeated the measurements for binary mixtures of particles with unequal radii---the standard model systems used in studies of glassy dynamics and of binary crystal formation---and obtain essentially the same behavior: the crossover to the memory-bound regime occurs at the same system size, and the asymptotic speedup for $N > 10^{5}$ again saturates at $15$--$25\%$. This is to be expected, since size polydispersity changes the arithmetic of the collision-time prediction but not the irregular, calendar-dictated order in which the particle data are touched, which is the origin of the cache misses.

The gain also grows with density. Increasing the packing fraction shortens the mean free path and therefore the mean time between collisions, so that the number of events per unit of simulated time rises while the number of arithmetic operations needed to resolve each event stays constant. The simulation becomes correspondingly more memory-bound, and the fraction of the total execution time that the prefetch pipeline can recover increases: in the dense fluid and in the metastable and solid branches, where EDMD studies of nucleation, aging, and glassy dynamics are typically carried out, we observe speedups above those quoted for the state points of Sec.~\ref{sec:benchmarks}. The optimization is thus most effective precisely in the regime---large, dense systems run for long trajectories---in which EDMD is most expensive.

The optimization is general: it applies to any event-driven simulation that advances through an ordered event calendar, since such a calendar always exposes a look-ahead window. Natural extensions include continuously polydisperse mixtures; inelastic hard particles for granular media; active matter, including Vicsek-type models with hard-core interactions~\cite{murase2026}; and anisotropic particles such as ellipsoids, polyhedra, or patchy colloids~\cite{donev2005b}, where the larger computational cost per collision prediction leaves even more room to hide memory latency. Beyond hard-particle EDMD, the same principle carries over to event-driven simulations of stepped potentials and to kinetic Monte Carlo methods, suggesting that hardware-aware event scheduling opens a broadly applicable axis of optimization for discrete-event simulation.

\begin{acknowledgments}
The authors are grateful to Prof.\ Michael Engel and Prof.\ Nobuyasu Ito for helpful discussions. M.I. was supported by JSPS KAKENHI Grant Number 23K03246. Part of the computations were performed using the facilities of the Supercomputer Center, ISSP, Univ.\ of Tokyo.
\end{acknowledgments}

\appendix
\section{Comparison with the Newtonian event chain}\label{app:nec}

Smallenburg~\cite{smallenburg2022} reports that EDMD is more efficient than the Newtonian event chain Monte Carlo (NEC) (Table 1 therein). This is, however, algorithmically counterintuitive: in EDMD all particles move collectively under Newtonian dynamics, so the next collision can occur anywhere in the system and consecutive events access particle data in an essentially random pattern across the whole simulation domain; in NEC, by contrast, only a single particle moves at a time, and successive collisions are confined to a local neighborhood. Motivated by this apparent discrepancy, we compare the performance of our newly developed EDMD code, with and without prefetch, against NEC, and re-examine the claim of Ref.~\cite{smallenburg2022}.

The NEC algorithm, proposed by Klement and Engel~\cite{klement2019}, combines features of event-chain Monte Carlo (ECMC) and EDMD. As in ECMC, only a single active particle moves at a time in NEC, so that each collision event is confined to a local neighborhood. In addition, each particle carries a velocity drawn from the Maxwell--Boltzmann distribution, and each collision is resolved as an elastic exchange of velocity between the two particles involved. For these two reasons, NEC is known to equilibrate hard-particle systems more efficiently than EDMD. Viewed as a Markov-chain Monte Carlo algorithm, NEC breaks detailed balance but satisfies local detailed balance, which is sufficient to guarantee global balance. NEC therefore reaches the statistically correct stationary state despite displacing and colliding only a single particle at a time.

NEC is also well suited to parallelization. In EDMD, a chain of collisions can causally connect two events that occur nearly simultaneously at spatially distant locations~\cite{miller2004}; in NEC, by contrast, only a single particle (one chain) moves at any instant, so running multiple chains concurrently with minimal interference can, in principle, yield efficient parallelization. Domain-decomposition parallelization of NEC has been demonstrated~\cite{klement2021}, although the same work also reports a drawback: splitting the system into subdomains degrades the efficiency, measured as the diffusion coefficient per unit CPU time.

For the simpler straight ECMC (SEC), in which the displacement direction does not involve Newtonian velocities, Li \emph{et al.}~\cite{li2021} instead developed a thread-parallel scheme that runs multiple chains concurrently without domain decomposition, resolving collisions within each chain through minimal inter-thread interference and achieving high efficiency with favorable scaling. This approach, however, currently applies only to cases with a simple displacement direction such as SEC: in NEC, where the displacement direction is governed by the more complex Newtonian velocities, two active particles can collide with each other, and resolving such active--active collisions is difficult without strict inter-thread synchronization.

\begin{table*}[t]
\caption{Throughput (events per second, single core) of NEC and of the EDMD code
  without and with prefetch (the parentheses denote ratios to the
  without-prefetch case), for 3D monodisperse hard spheres at
  $\eta_{\mathrm{3D}} = 0.49$ on CPU3 (Table~\ref{tab:hardware2}). For NEC an
  event is a particle displacement; for EDMD it is a collision.
  Because these two kinds of event are not equivalent, the numbers measure
  the computational cost per elementary event rather than the efficiency of
  either method in sampling or in simulating the dynamics (see text).\label{tab:nec}}
\begin{tabular}{@{}rrrr@{}}
\toprule
$N$ & NEC & EDMD (without prefetch) & EDMD (with prefetch) \\
\midrule
      2\,048 & $8.3 \times 10^5\ (0.86)$ & $9.6 \times 10^5$ & $9.6 \times 10^5\ (1.00)$ \\
     16\,384 & $8.0 \times 10^5\ (0.87)$ & $9.2 \times 10^5$ & $9.3 \times 10^5\ (1.01)$ \\
    131\,072 & $7.9 \times 10^5\ (1.88)$ & $4.2 \times 10^5$ & $5.0 \times 10^5\ (1.19)$ \\
 1\,048\,576 & $6.2 \times 10^5\ (1.59)$ & $3.9 \times 10^5$ & $4.5 \times 10^5\ (1.15)$ \\
\bottomrule
\end{tabular}
\end{table*}

Table~\ref{tab:nec} compares the performance of NEC with that of our EDMD code with and without prefetch. The measurements were performed for a three-dimensional monodisperse system at packing fraction $\eta_{\mathrm{3D}} = 0.49$, starting from an equilibrated configuration on CPU3 (Table~\ref{tab:hardware2}). We measured the number of displacements per unit time for NEC and the number of collisions per unit time for EDMD.

These two quantities are not directly equivalent, and the comparison must be interpreted with corresponding caution. An EDMD collision changes the velocities of two particles while the whole system advances in physical time, whereas an NEC event displaces a single active particle while all others remain at rest; the amount of configurational change, and hence of statistical decorrelation, produced per event therefore differs between the two methods and depends on the state point. A proper comparison of the sampling efficiency would require a common physical yardstick, such as the CPU time needed for the mean-square displacement to reach a given value or for a structural correlation function to decay~\cite{klement2019}, which is beyond the scope of this appendix. What Table~\ref{tab:nec} does measure is the computational cost of a single elementary event, and in particular how this cost changes once the data no longer fit in the cache. This is precisely the aspect in which the two methods differ through their memory-access patterns, and the aspect addressed by the present optimization.

The results show that for small systems that fit within the processor cache ($N \lesssim 10^4$), EDMD with prefetch processes slightly more events per second than NEC; once the system grows large enough ($N \gtrsim 10^5$) that the particle data no longer fit in the cache, NEC processes more events per second than EDMD both with and without prefetch. The event throughput of NEC decreases only by about 25\% between $N = 2\,048$ and $N = 1\,048\,576$, whereas that of EDMD decreases by a factor of 2--2.5. This outcome is consistent with the algorithmic intuition discussed above: the local access pattern of NEC keeps the cost per event nearly independent of $N$, whereas the global, pseudo-random access pattern of EDMD does not.

Reference~\cite{smallenburg2022} compares its own highly optimized EDMD implementation (the SingleEvent code) against the NEC code implemented in HOOMD-blue.\footnote{\texttt{https://github.com/glotzerlab/hoomd-blue}; the specific branch cited in Ref.~\cite{smallenburg2022} is no longer available.} That work also examines the effect of the benchmarking protocol---cache sharing among 16 concurrent jobs---and confirms that EDMD retains its advantage even when each CPU is dedicated to a single job. A difference in machine load therefore cannot explain the apparent advantage of EDMD. Our results instead suggest that this advantage may stem, at least in part, from an asymmetry in the degree of optimization between the two implementations: the EDMD code was extensively tuned, whereas the NEC code used for the comparison still leaves room for optimization. When compared against a comparably optimized NEC implementation, our measurements show that NEC achieves the higher event throughput of the two, particularly for large systems. Given the non-equivalence of the events discussed above, we do not draw from this a general conclusion about which method samples the equilibrium distribution more efficiently; we only conclude that the cost per event of NEC, unlike that of EDMD, is largely insensitive to the cache size.

Most importantly, the two methods serve different purposes, and this distinction should be kept in mind when comparing them. As discussed above, NEC is a highly efficient algorithm for sampling the equilibrium distribution. Although NEC can be used to study configurational relaxation and processes such as nucleation in algorithmic time, its trajectories do not directly reproduce physical Newtonian dynamics. Consequently, physical time-correlation functions and transport coefficients cannot be obtained directly from NEC trajectories. EDMD, in contrast, simulates physically correct Newtonian dynamics, so accelerating EDMD remains an important goal for obtaining dynamical quantities. The prefetch-based EDMD algorithm developed here is not intended to compete with NEC for purposes such as equilibration, where NEC may well be preferable; it is a useful approach for accelerating EDMD in applications that require the reproduction of true Newtonian dynamics.

\section{Dependence on the processor}\label{app:cpu}

\begin{table*}[t]
\caption{Processors used for the comparison of \ref{app:cpu}. CPU1 is the
  machine used for the benchmarks of Sec.~\ref{sec:benchmarks}
  (Table~\ref{tab:hardware}). The L2 entry is the capacity per core and the L3
  entry the capacity shared across the die or package.
  The compiler version and the optimization flags are given separately
  for each machine. The source code and all other build settings are
  identical, and on every machine the with- and without-prefetch variants
  were built with the same compiler and flags.\label{tab:hardware2}}
\begin{tabular}{@{}llllll@{}}
\toprule
Hardware   & CPU1 & CPU2 & CPU3 & CPU4 & CPU5 \\
\midrule
CPU        & Intel Xeon & Intel Xeon & Intel Xeon & Intel Core & AMD Ryzen \\
           & Gold 6312U & Gold 6338  & E5-1660    & i7-13700H  & 9 3950X   \\
Cores      & 24         & 32         & 6          & 6P + 8E    & 16        \\
Cache (L2) & 1280\,KB   & 1280\,KB   & 512\,KB    & 1280\,KB   & 512\,KB   \\
Cache (L3) & 36\,MB     & 48\,MB     & 15\,MB     & 24\,MB     & 64\,MB    \\
Memory     & 256\,GB    & 128\,GB    & 256\,GB    & 32\,GB     & 32\,GB    \\
\midrule
Compiler & \texttt{ifort} & \texttt{ifort} & \texttt{ifort} & \texttt{ifort} & \texttt{ifort} \\
Version  & 2021.10 & 2021.10 & 2021.10 & 2021.10 & 2021.10 \\
Flags    & \texttt{-O3} & \texttt{-O3} & \texttt{-O3} & \texttt{-O3} & \texttt{-O3} \\
               & \texttt{-qopenmp-simd} & \texttt{-qopenmp-simd} & \texttt{-qopenmp-simd} & \texttt{-qopenmp-simd} & \texttt{-qopenmp-simd} \\
               & \texttt{-xAVX} & \texttt{-xAVX} & \texttt{-xAVX} & \texttt{-xAVX} & \texttt{-mavx} \\
\bottomrule
\end{tabular}
\end{table*}

\begin{figure}[tb]
  \centering
  \includegraphics[width=\columnwidth]{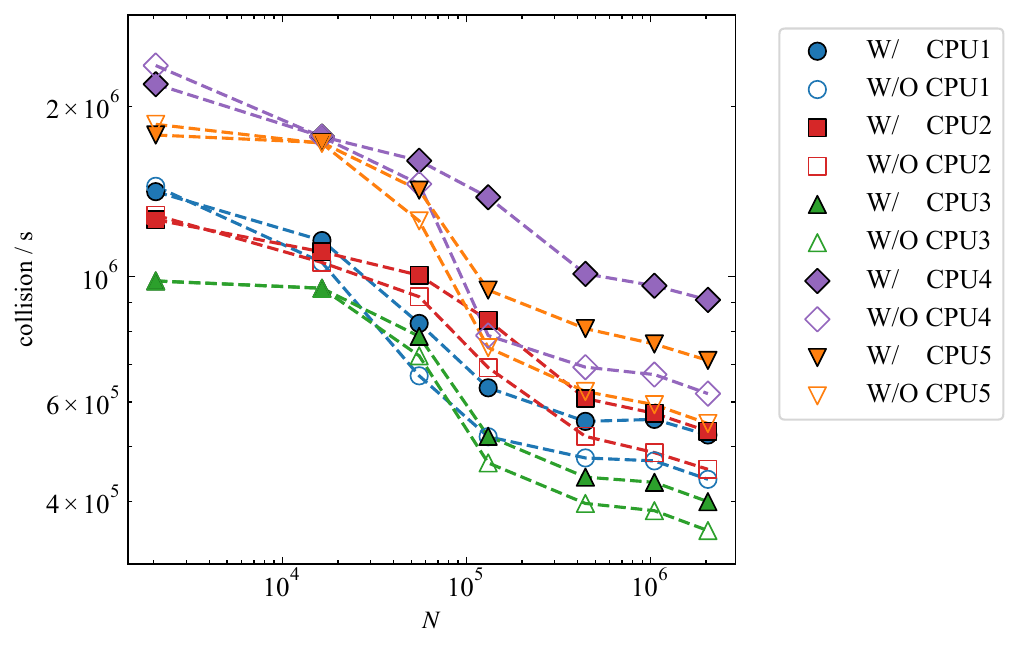}
  \caption{System-size dependence of the number of collisions per CPU second for
  3D monodisperse hard spheres at $\eta = 0.49$, measured on the five
  processors of Table~\ref{tab:hardware2}, comparing the codes without and with
  prefetch.}
  \label{fig:size_dep_3D2}
\end{figure}

\begin{figure}[tb]
  \centering
  \includegraphics[width=\columnwidth]{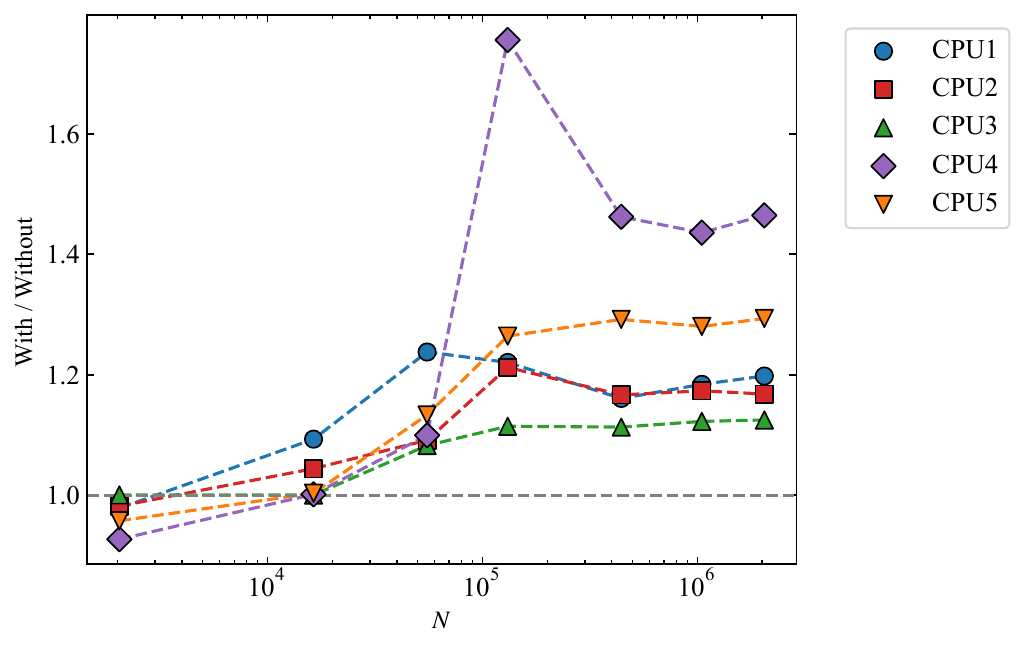}
  \caption{Speedup ratio (with prefetch / without prefetch) as a function of
  system size $N$ for 3D hard spheres, for each of the processors listed in
  Table~\ref{tab:hardware2}.}
  \label{fig:speedup_ratio2}
\end{figure}

The magnitude of the speedup produced by software prefetching is not a property
of the algorithm alone: it is governed by the ratio of the memory latency that
has to be hidden to the amount of useful work available to hide it with. Both
quantities are hardware dependent---the former through the cache hierarchy, the
memory controller, and the DRAM generation, the latter through the issue width
and the clock frequency of the core---so the crossover system size and the
height of the speedup plateau reported in Sec.~\ref{sec:benchmarks} should be
expected to vary from machine to machine. To quantify this variation we
repeated the three-dimensional benchmark on five processors spanning server,
workstation, mobile, and desktop classes, and covering two vendors and four
microarchitecture generations. Their specifications are summarized in
Table~\ref{tab:hardware2}.

The measurement protocol is identical to that of Sec.~\ref{sec:benchmarks}:
monodisperse hard spheres at $\eta_{\mathrm{3D}} = 0.49$, initialized on an fcc
lattice, relaxed into the fluid, and then run for at least $10^{8}$ collisions
with the throughput averaged over the production run. The timing procedure is
also the same as described there: each data point is the average of five
repeated runs started from the same equilibrated configuration, and for each
system size the runs with and without prefetch were executed concurrently on
the same machine as two simultaneous jobs, so that, as discussed there, their
ratio is fair, whereas the absolute throughputs include the effect of sharing
the L3 cache and the memory bandwidth. The only difference concerns CPU4: on
this processor the runs were executed several times in succession, and the
average was taken over five runs performed after the measured throughput had
stabilized. On
each machine the code was compiled natively with the compiler and flags listed
in Table~\ref{tab:hardware2}; in particular, the vector-instruction option was
chosen so that the same AVX code path is used on the Intel and AMD processors.

Figure~\ref{fig:size_dep_3D2} shows the resulting throughput and
Fig.~\ref{fig:speedup_ratio2} the corresponding speedup ratio. The speedup is
close to unity for small systems, apart from the small overhead of the
prefetch instructions themselves, and rises clearly above unity only once the
working set exceeds the on-chip cache, confirming that the mechanism is indeed the masking
of cache-miss latency rather than any incidental change in instruction
scheduling. The saturated value, by contrast, differs markedly between
machines. On the processors where the effect is most pronounced the throughput
improves by roughly 40--70\%, appreciably more than the 15--25\% quoted for
CPU1 in Sec.~\ref{sec:benchmarks}.

Two practical points follow. The first is that the prefetch distance was not
re-tuned for any of these machines. The depth of the pipeline---three events
ahead---is dictated by the length of the pointer-chasing dependency chain
$P_i \rightarrow P_j \rightarrow \mathrm{NN}$ described in
Sec.~\ref{sec:prefetch}, not by a machine-specific latency constant, and the
fact that a single, unmodified setting yields a substantial gain on every
processor tested indicates that the optimization is robust and portable rather
than the result of fitting to one particular microarchitecture. The second is
that the gain reported in the main text should be read as a conservative
estimate. CPU1 is, of the machines available to us, among the least favorable
for this optimization; on commodity desktop and workstation hardware, where a
large fraction of production EDMD work is actually carried out, the improvement
is considerably larger.

\bibliographystyle{apsrev4-2}
\bibliography{refs}

@article{royall2024,
  author  = {Royall, C. Patrick and Charbonneau, Patrick and Dijkstra, Marjolein
             and Russo, John and Smallenburg, Frank and Speck, Thomas
             and Valeriani, Chantal},
  title   = {Colloidal hard spheres: Triumphs, challenges, and mysteries},
  journal = {Rev. Mod. Phys.},
  volume  = {96},
  pages   = {045003},
  year    = {2024},
  doi     = {10.1103/RevModPhys.96.045003}
}

@article{alder1957,
  author  = {Alder, B. J. and Wainwright, T. E.},
  title   = {Phase Transition for a Hard Sphere System},
  journal = {J. Chem. Phys.},
  volume  = {27},
  pages   = {1208},
  year    = {1957},
  doi     = {10.1063/1.1743957}
}

@article{alder1959,
  author  = {Alder, B. J. and Wainwright, T. E.},
  title   = {Studies in Molecular Dynamics. I. General Method},
  journal = {J. Chem. Phys.},
  volume  = {31},
  pages   = {459},
  year    = {1959},
  doi     = {10.1063/1.1730376}
}

@article{wood1957,
  author  = {Wood, W. W. and Jacobson, J. D.},
  title   = {Preliminary Results from a Recalculation of the Monte Carlo
             Equation of State of Hard Spheres},
  journal = {J. Chem. Phys.},
  volume  = {27},
  pages   = {1207},
  year    = {1957},
  doi     = {10.1063/1.1743956}
}

@article{hoover1968,
  author  = {Hoover, W. G. and Ree, F. H.},
  title   = {Melting Transition and Communal Entropy for Hard Spheres},
  journal = {J. Chem. Phys.},
  volume  = {49},
  pages   = {3609},
  year    = {1968},
  doi     = {10.1063/1.1670641}
}

@article{isobe2015,
  author  = {Isobe, Masaharu and Krauth, Werner},
  title   = {Hard-sphere melting and crystallization with event-chain
             {M}onte {C}arlo},
  journal = {J. Chem. Phys.},
  volume  = {143},
  pages   = {084509},
  year    = {2015},
  doi     = {10.1063/1.4929529}
}

@article{alder1962,
  author  = {Alder, B. J. and Wainwright, T. E.},
  title   = {Phase Transition in Elastic Disks},
  journal = {Phys. Rev.},
  volume  = {127},
  pages   = {359},
  year    = {1962},
  doi     = {10.1103/PhysRev.127.359}
}

@article{bernard2011,
  author  = {Bernard, Etienne P. and Krauth, Werner},
  title   = {Two-Step Melting in Two Dimensions: First-Order Liquid-Hexatic
             Transition},
  journal = {Phys. Rev. Lett.},
  volume  = {107},
  pages   = {155704},
  year    = {2011},
  doi     = {10.1103/PhysRevLett.107.155704}
}

@article{engel2013,
  author  = {Engel, Michael and Anderson, Joshua A. and Glotzer, Sharon C.
             and Isobe, Masaharu and Bernard, Etienne P. and Krauth, Werner},
  title   = {Hard-disk equation of state: First-order liquid-hexatic transition
             in two dimensions with three simulation methods},
  journal = {Phys. Rev. E},
  volume  = {87},
  pages   = {042134},
  year    = {2013},
  doi     = {10.1103/PhysRevE.87.042134}
}

@article{auer2001,
  author  = {Auer, S. and Frenkel, D.},
  title   = {Prediction of absolute crystal-nucleation rate in hard-sphere
             colloids},
  journal = {Nature},
  volume  = {409},
  pages   = {1020},
  year    = {2001},
  doi     = {10.1038/35059035}
}

@article{pusey2009,
  author  = {Pusey, P. N. and Zaccarelli, E. and Valeriani, C. and Sanz, E.
             and Poon, W. C. K. and Cates, M. E.},
  title   = {Hard spheres: crystallization and glass formation},
  journal = {Philos. Trans. R. Soc. A},
  volume  = {367},
  pages   = {4993},
  year    = {2009},
  doi     = {10.1098/rsta.2009.0181}
}

@article{zaccarelli2009,
  author  = {Zaccarelli, E. and Valeriani, C. and Sanz, E. and Poon, W. C. K.
             and Cates, M. E. and Pusey, P. N.},
  title   = {Crystallization of Hard-Sphere Glasses},
  journal = {Phys. Rev. Lett.},
  volume  = {103},
  pages   = {135704},
  year    = {2009},
  doi     = {10.1103/PhysRevLett.103.135704}
}

@article{bommineni2019,
  author  = {Bommineni, Praveen K. and Varela-Rosales, Nydia R.
             and Klement, Marco and Engel, Michael},
  title   = {Complex Crystals from Size-Disperse Spheres},
  journal = {Phys. Rev. Lett.},
  volume  = {122},
  pages   = {128005},
  year    = {2019},
  doi     = {10.1103/PhysRevLett.122.128005}
}

@article{bommineni2020,
  author  = {Bommineni, Praveen K. and Klement, Marco and Engel, Michael},
  title   = {Spontaneous Crystallization in Systems of Binary Hard Sphere
             Colloids},
  journal = {Phys. Rev. Lett.},
  volume  = {124},
  pages   = {218003},
  year    = {2020},
  doi     = {10.1103/PhysRevLett.124.218003}
}

@article{rayavarapu2025,
  author  = {Rayavarapu, Aditya N. and Panchi, Nitesh and Engel, Michael
             and Bommineni, Praveen K.},
  title   = {Formation of hexagonal binary crystals in additive hard disk
             mixtures},
  journal = {J. Chem. Phys.},
  volume  = {163},
  pages   = {154503},
  year    = {2025},
  doi     = {10.1063/5.0284074}
}

@article{pusey1987,
  author  = {Pusey, P. N. and van Megen, W.},
  title   = {Observation of a Glass Transition in Suspensions of Spherical
             Colloidal Particles},
  journal = {Phys. Rev. Lett.},
  volume  = {59},
  pages   = {2083},
  year    = {1987},
  doi     = {10.1103/PhysRevLett.59.2083}
}

@article{parisi2010,
  author  = {Parisi, Giorgio and Zamponi, Francesco},
  title   = {Mean-field theory of hard sphere glasses and jamming},
  journal = {Rev. Mod. Phys.},
  volume  = {82},
  pages   = {789},
  year    = {2010},
  doi     = {10.1103/RevModPhys.82.789}
}

@article{isobe2016dft,
  author  = {Isobe, Masaharu and Keys, Aaron S. and Chandler, David
             and Garrahan, Juan P.},
  title   = {Applicability of Dynamic Facilitation Theory to Binary Hard Disk
             Systems},
  journal = {Phys. Rev. Lett.},
  volume  = {117},
  pages   = {145701},
  year    = {2016},
  doi     = {10.1103/PhysRevLett.117.145701}
}

@article{alder1970,
  author  = {Alder, B. J. and Wainwright, T. E.},
  title   = {Decay of the Velocity Autocorrelation Function},
  journal = {Phys. Rev. A},
  volume  = {1},
  pages   = {18},
  year    = {1970},
  doi     = {10.1103/PhysRevA.1.18}
}

@article{isobe2008,
  author  = {Isobe, Masaharu},
  title   = {Long-time tail of the velocity autocorrelation function in a
             two-dimensional moderately dense hard-disk fluid},
  journal = {Phys. Rev. E},
  volume  = {77},
  pages   = {021201},
  year    = {2008},
  doi     = {10.1103/PhysRevE.77.021201}
}

@article{isobe2009,
  author  = {Isobe, Masaharu},
  title   = {Molecular Dynamics Study of Long-Time Tail in Two-Dimensional
             Fluids},
  journal = {Prog. Theor. Phys. Suppl.},
  volume  = {178},
  pages   = {72},
  year    = {2009},
  doi     = {10.1143/PTPS.178.72}
}

@article{isobe2012bop,
  author  = {Isobe, Masaharu and Alder, Berni J.},
  title   = {Generalized bond order parameters to characterize transient
             crystals},
  journal = {J. Chem. Phys.},
  volume  = {137},
  pages   = {194501},
  year    = {2012},
  doi     = {10.1063/1.4766358}
}

@article{isobe2003,
  author  = {Isobe, Masaharu},
  title   = {Velocity statistics in two-dimensional granular turbulence},
  journal = {Phys. Rev. E},
  volume  = {68},
  pages   = {040301(R)},
  year    = {2003},
  doi     = {10.1103/PhysRevE.68.040301}
}

@article{isobe2012granular,
  author  = {Isobe, Masaharu},
  title   = {GRANULAR TURBULENCE IN TWO DIMENSIONS: MICROSCALE REYNOLDS NUMBER AND FINAL CONDENSED STATES},
  journal = {Int. J. Mod. Phys. C},
  volume  = {23},
  pages   = {1250032},
  year    = {2012}
}

@article{murase2026,
  author  = {Murase, Nobuaki and Isobe, Masaharu},
  title   = {Phase Transition of Hard Disk Systems with Vicsek-type Interactions},
  journal = {J. Phys. Soc. Jpn.},
  volume  = {95},
  pages   = {054001},
  year    = {2026}
}

@book{rapaport2004,
  author    = {Rapaport, D. C.},
  title     = {The Art of Molecular Dynamics Simulation},
  edition   = {2nd},
  publisher = {Cambridge University Press},
  address   = {Cambridge},
  year      = {2004}
}

@article{isobe2016review,
  author  = {Isobe, Masaharu},
  title   = {Hard sphere simulation in statistical physics -- methodologies
             and applications},
  journal = {Mol. Simul.},
  volume  = {42},
  pages   = {1317},
  year    = {2016},
  doi     = {10.1080/08927022.2016.1139106}
}

@incollection{erpenbeck1977,
  author    = {Erpenbeck, J. J. and Wood, W. W.},
  title     = {Molecular Dynamics Techniques for Hard-Core Systems},
  booktitle = {Statistical Mechanics B: Modern Theoretical Chemistry},
  volume    = {6},
  editor    = {Berne, B. J.},
  chapter   = {1},
  pages     = {1},
  publisher = {Plenum},
  address   = {New York},
  year      = {1977}
}

@article{rapaport1980,
  author  = {Rapaport, D. C.},
  title   = {The event scheduling problem in molecular dynamic simulation},
  journal = {J. Comput. Phys.},
  volume  = {34},
  pages   = {184},
  year    = {1980},
  doi     = {10.1016/0021-9991(80)90104-7}
}

@article{shida1992,
  author  = {Shida, K. and Anzai, Y.},
  title   = {Reduction of the event-list for molecular dynamic simulation},
  journal = {Comput. Phys. Commun.},
  volume  = {69},
  pages   = {317},
  year    = {1992},
  doi     = {10.1016/0010-4655(92)90173-V}
}

@article{marin1993,
  author  = {Mar\'{i}n, M. and Risso, D. and Cordero, P.},
  title   = {Efficient algorithms for many-body hard particle molecular
             dynamics},
  journal = {J. Comput. Phys.},
  volume  = {109},
  pages   = {306},
  year    = {1993},
  doi     = {10.1006/jcph.1993.1219}
}

@article{marin1995,
  author  = {Mar\'{i}n, M. and Cordero, P.},
  title   = {An empirical assessment of priority queues in event-driven
             molecular dynamics simulation},
  journal = {Comput. Phys. Commun.},
  volume  = {92},
  pages   = {214},
  year    = {1995},
  doi     = {10.1016/0010-4655(95)00120-2}
}

@article{krantz1996,
  author  = {Krantz, Alan T.},
  title   = {Analysis of an efficient algorithm for the hard-sphere problem},
  journal = {ACM Trans. Model. Comput. Simul.},
  volume  = {6},
  pages   = {185},
  year    = {1996},
  doi     = {10.1145/240896.240897}
}

@article{paul2007,
  author  = {Paul, Gerald},
  title   = {A complexity {$O(1)$} priority queue for event driven molecular
             dynamics simulations},
  journal = {J. Comput. Phys.},
  volume  = {221},
  pages   = {615},
  year    = {2007},
  doi     = {10.1016/j.jcp.2006.06.042}
}

@article{smith1997,
  author  = {Smith, Scott W. and Hall, Carol K. and Freeman, Benny D.},
  title   = {Molecular Dynamics for Polymeric Fluids Using Discontinuous
             Potentials},
  journal = {J. Comput. Phys.},
  volume  = {134},
  pages   = {16},
  year    = {1997},
  doi     = {10.1006/jcph.1996.5510}
}

@article{lubachevsky1991,
  author  = {Lubachevsky, Boris D.},
  title   = {How to simulate billiards and similar systems},
  journal = {J. Comput. Phys.},
  volume  = {94},
  pages   = {255},
  year    = {1991},
  doi     = {10.1016/0021-9991(91)90222-7}
}

@article{isobe1999,
  author  = {Isobe, Masaharu},
  title   = {Simple and efficient algorithm for large scale molecular dynamics
             simulation in hard disk system},
  journal = {Int. J. Mod. Phys. C},
  volume  = {10},
  pages   = {1281},
  year    = {1999},
  doi     = {10.1142/S0129183199001042}
}

@article{donev2005,
  author  = {Donev, Aleksandar and Torquato, Salvatore and Stillinger, Frank H.},
  title   = {Neighbor list collision-driven molecular dynamics simulation for
             nonspherical hard particles. {I}. {A}lgorithmic details},
  journal = {J. Comput. Phys.},
  volume  = {202},
  pages   = {737},
  year    = {2005},
  doi     = {10.1016/j.jcp.2004.08.014}
}

@article{donev2005b,
  author  = {Donev, Aleksandar and Torquato, Salvatore and Stillinger, Frank H.},
  title   = {Neighbor list collision-driven molecular dynamics simulation for
             nonspherical hard particles. {II}. {A}pplications to ellipses and
             ellipsoids},
  journal = {J. Comput. Phys.},
  volume  = {202},
  pages   = {765},
  year    = {2005},
  doi     = {10.1016/j.jcp.2004.08.025}
}

@article{miller2004,
  author  = {Miller, Sebastian and Luding, Stefan},
  title   = {Event-driven molecular dynamics in parallel},
  journal = {J. Comput. Phys.},
  volume  = {193},
  pages   = {306},
  year    = {2004},
  doi     = {10.1016/j.jcp.2003.08.009}
}

@article{smallenburg2022,
  author  = {Smallenburg, Frank},
  title   = {Efficient event-driven simulations of hard spheres},
  journal = {Eur. Phys. J. E},
  volume  = {45},
  pages   = {22},
  year    = {2022},
  doi     = {10.1140/epje/s10189-022-00180-8}
}

@article{bannerman2011,
  author  = {Bannerman, Marcus N. and Sargant, Rebecca and Lue, Leo},
  title   = {{DynamO}: A free {$\mathcal{O}(N)$} general event-driven molecular
             dynamics simulator},
  journal = {J. Comput. Chem.},
  volume  = {32},
  pages   = {3329},
  year    = {2011},
  doi     = {10.1002/jcc.21915}
}

@article{klement2019,
  author  = {Klement, Marco and Engel, Michael},
  title   = {Efficient equilibration of hard spheres with {N}ewtonian event
             chains},
  journal = {J. Chem. Phys.},
  volume  = {150},
  pages   = {174108},
  year    = {2019},
  doi     = {10.1063/1.5090882}
}

@article{li2021,
  author  = {Li, Botao and Todo, Synge and Maggs, A. C. and Krauth, Werner},
  title   = {Multithreaded event-chain {M}onte {C}arlo with local times},
  journal = {Comput. Phys. Commun.},
  volume  = {261},
  pages   = {107702},
  year    = {2021},
  doi     = {10.1016/j.cpc.2020.107702}
}

@article{alder1968,
  author  = {Alder, B. J. and Hoover, W. G. and Young, D. A.},
  title   = {Studies in Molecular Dynamics. {V}. High-Density Equation of State
             and Entropy for Hard Disks and Spheres},
  journal = {J. Chem. Phys.},
  volume  = {49},
  pages   = {3688},
  year    = {1968},
  doi     = {10.1063/1.1670653}
}

@article{klement2021,
    author = {Klement, Marco and Lee, Sangmin and Anderson, Joshua A. and Engel, Michael},
    title = {Newtonian Event-Chain Monte Carlo and Collision Prediction
with Polyhedral Particles},
    journal = {Journal of Chemical Theory and Computation},
    volume = {17},
    number = {8},
    pages = {4686-4696},
    year = {2021},
    month = {08},
    issn = {1549-9618},
    doi = {10.1021/acs.jctc.1c00311},
    url = {https://doi.org/10.1021/acs.jctc.1c00311},
    eprint = {https://pubs.acs.org/jctcce/article-pdf/17/8/4686/8289559/ct1c00311.pdf},
}

\end{document}